# QUBO Formulations of Optimized Finite State Machine Sequences

Robert A. Dunn

Lockheed Martin Corporation, USA

## Abstract

We present a means of creating optimal state transition sequences as an ordered set of distinct actions. We expand our earlier work on cellular automata by considering the selection of operations on the state from multiple options, with examples presented for unconstrained operations on fixed-size states (Rubik’s cube), constrained operations on fixed-size states (sliding tile puzzles), pattern-matching replacement operations on variable-size states (automated proof generation), and multiple input / multiple output algorithm construction on variable-size states (the Minimum Circuit Size Problem).

## I. Introduction

In a previous work [1], we developed techniques for QUBO implementations of cellular automata by reframing the problem of sequential state progression as a single graph wherein the global Hamiltonian is minimized when each cell in each generation is in a state consistent with the governing rule of the cellular automata and the initial conditions. An interesting result of this view was the generalization of the concept of initial conditions, in that they need not be the first generation of the automata; any cell or group of cells may be specified, allowing (when applicable) effectively running the cellular automata system in reverse. Running cellular automata in reverse is generally an NP-hard satisfiability problem.

We now consider the case of Finite State Machines (FSMs) with specified initial and final states. The problem becomes constructing a sequence of operations which, when applied to the initial state, will result in the final state. It is also possible, alternatively, to specify a partial set of state variables, or a range of state variable values, as part of a problem definition. An example would be a sequence of electronic component power-ons, with transient currents, such that the total current draw does not exceed a given limit during the sequence. We do not elaborate further on this problem here. Planning as a satisfiability problem has been previously explored [2], which this paper extends by considering both optimization and developing the techniques for avoiding anomalous operations.

There are many possible optimization goals for FSMs defined in this manner:

- Minimizing the number of operations
- Minimizing the total cost of operations (if operations have differing costs)
- Composite cost functions for multi-objective optimization
- Etc.

For clarity, we restrict the examples in this paper to those minimizing the number of non-trivial operations in the solution. All logic qubits in this paper are (0,1) rather than Ising spins (-1,1).

## II. Comparison with Graph Traversal Problems

Finite State Machines under deterministic rule sets such that the number of possible states is finite and well-behaved can be equivalently expressed as a directed graph of system states (nodes) and operations (edges) between the states. In such cases, graph traversal algorithms can be applied to determine which path satisfies operation dependencies and global optimization criteria. The path from any given starting node to the chosen end node may be constructed such that each step is a valid path and the total path best satisfies any additional criteria such as shortest length or (for weighted paths) lowest total cost. This does not imply graph traversal is the best method for all such studies, but it provides an illuminating comparison for the approaches we develop. The construction of QUBOs for optimized graph traversal is a simple variation of the Hamiltonian cycle approach developed in [3].

For graphs with a small number of vertices, traversal may be an efficient means of solving the optimization problem. However, for sufficiently large problems the number of possible system states (and thus the number of graph vertices) may be prohibitive.

As a simple example, consider the case of sorting a list of values by means of pairwise element swaps. For a list of 4 values there are $4! = 24$ vertices representing possible system states (Figure 1). A graph of N nodes of maximum graph depth M from the sorted state can be solved using a QUBO of $O(NM)$ logical qubits, with one qubit needed to describe whether a given node is visited in a given step. This approach requires the explicit construction of all nodes and edges, which requires a number of computations factorial in the number of elements in the state. Both the graph traversal and finite state machine approaches to the problem need *a priori* knowledge of the maximum number of steps, which is the maximum distance in the graph from the farthest node to the solution node.

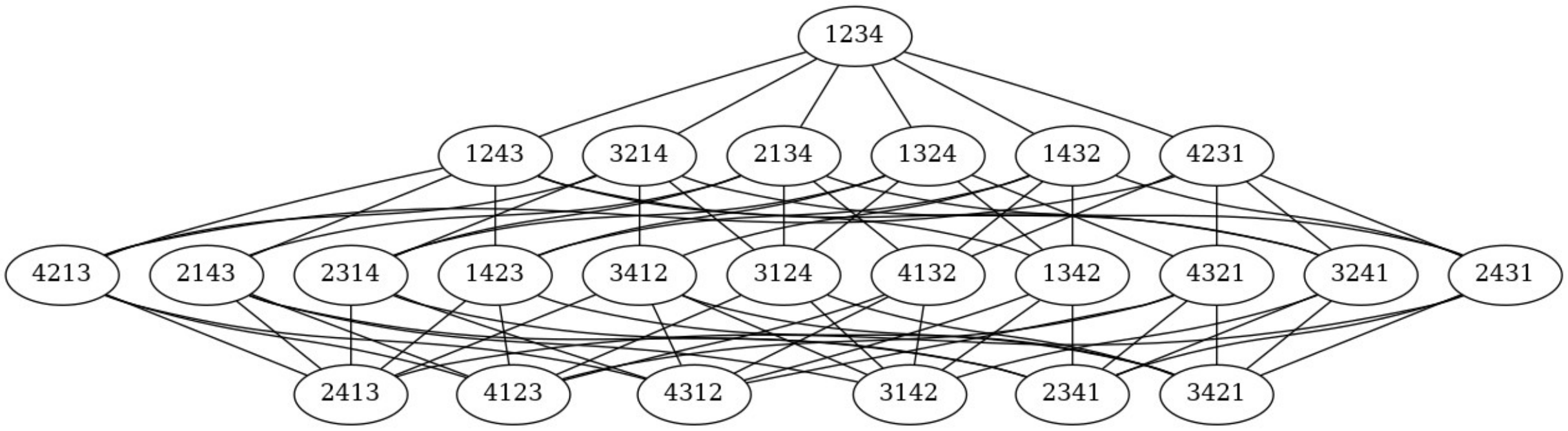

*Figure 1The 4-item sorting problem, expressed as a graph traversal of all possible states (nodes) under pairwise swaps (edges).*

We now consider, instead of explicit pre-run vertex construction, the representation of the problem as a series of system state transitions where the vertices are dynamically computed. A list of N elements can always be sorted in (at most) N-1 pairwise element swaps. Therefore, we need N states to represent the time history of the FSM to sort the states. It is worth noting that this is not an $O(N)$ sorting algorithm, because the end state is already known. The development of a QUBO algorithm to sort arrays of data can be found in [4].

There are 6 available swap operations at each step of solving the 4-element swapping problem, and we introduce a $7^{th}$ operation – the null operation in which states $n$ and $n+1$ are identical. The null operation, analogous to an identity operator and hereinafter referred to as a “no-op”, is essential both for solution consistency and certain optimizations. Minimizing the number of non-trivial operations, which is equivalent to finding the shortest graph path, can now be expressed as maximizing the number of no-op’s in a sequence of operations that result in the end (sorted) state.

**Algorithm 1:** Sorting a list

**Input:** Initial (scrambled) and Final (sorted) states of the list

**Output:** The ordered sequence of operations, and the state of the list at each step of the finite state machine evolution

```
for i = 1 to N-1
    select exactly 1 operation for this step
    apply the selected operation to the state at step i to get the state at step i+1
end for
```

Graphically, sorting a list of four elements via a finite state machine using the method described in Algorithm 1 is shown in Figure 2.

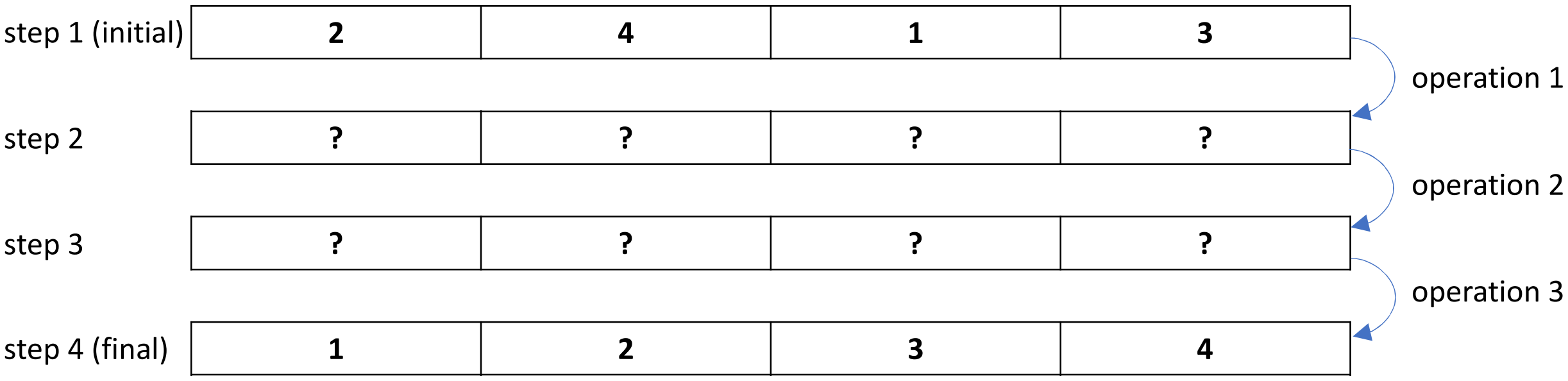

*Figure 2 Sorting a representative 4-element list via pairwise swap operations.*

One logical qubit is required to represent the selected status of each operation at each internal step of the FSM, thus $7(N - 2)$ for this problem. We also require logical qubits to represent the value of the element at each position in the list, at each step of the FSM evolution – for this problem, that can be accomplished by 2 logical qubits (for each of the 4 possible element values) for 4 positions in $N - 2$ unknown states.

If we define the variable indicating the selection of operation to swap positions x and y at step $i$ as swap_x_y_i, and the selection of a no-op at step $i$ as noop_i, then the constraint to select exactly one operation at a given step is simply:

$$\left( noop_i \quad + \sum_{all\ swaps} swap_x_y_i \right)^2 = 1$$

A QUBO formulation of problems necessitates manually unrolling all loops and expanding all operations in the construction of the problem Hamiltonian. Fortunately, such considerations are highly regular in structure and easily automated. For example, the application of the operation to swap the $2^{nd}$ and $3^{rd}$ list elements at the second step is (in pseudocode), where the system state is represented as state[position][step]:

**Algorithm 2:** Swapping the $2^{nd}$ and $3^{rd}$ list elements at operation 2 of the Finite State Machine

```
if (swap_2_3_2 is 1) then
    state[1][3] = state[1][2]        the element in position1 is the same for steps 2 and 3
    state[2][3] = state[3][2]        the 3rd element in step 2 equals the 2nd element in step 3
    state[3][3] = state[2][2]        the 2nd element in step 2 equals the 3rd element in step 3
    state[4][3] = state[4][2]        the 4th element is the same for steps 2 and 3
end if
```

Algorithm 2 is repeated for each possible operation at each step of the finite state machine. The method for implementing the conditional assignment is straightforward but does result in 3-local terms in the Hamiltonian which typically require order reduction to run in QUBO form on current hardware systems.

In simplest form, using single qubit variables A, B, and C, the statement:

```
if (C is True)
then
   A = B
end if
```

contributes the following to the problem Hamiltonian:

$$H_{\text{conditional}} = C ( A + B - 2 A B )$$

In general, any combination of statements inside the conditional branch can be multiplied by the conditional variable (which may itself be computed from other variables) to add conditional terms to the overall Hamiltonian. If-else statements can be performed in similar means [5].

While the form of the pseudocode above is similar to traditional structured programming, there are key differences – most notably that there is no statement order. Rather, the Hamiltonian term describes a relationship between the variables. It is not the case that if C is true, then variable A is subsequently set to the value of variable B. Instead, this expresses the fact that (when the Hamiltonian is in its lowest energy state) variables A and B have the same value when variable C is true. Expressed as a logical constraint, this is equivalent to:

$$( C \text{ AND } (A == B) ) \text{ XOR } (\text{NOT } C) == \text{TRUE}$$

This subtle difference is vital in the solution of sequence generation such as presented here, because the selection of operations between the penultimate and final steps in the sequence is constrained by the foreknowledge of the final state. A simplified example of this effect is:

Consider the choice between two operations, with a Boolean variable C1 indicating operator 1 was selected, and Boolean variable C2 indicating operator 2 was selected. It is required that exactly one operator be chosen, ie. C1 XOR C2 = 1

If operator C1 is selected, then variables A and B have the same value. If operator C2 is selected, then variable A and D have the same value. In pseudocode:

**Example 1: Choosing between 2 operations**

```
choose exactly one of C1 and C2
if (C1 is 1) then
    A = B
end if
if (C2 is 1) then
    A = D
end if
```

In Hamiltonian form,

$$H = C1(A + B - 2AB) + C2(A + D - 2 AD) + (1 - C1 - C2)^2$$

this conveys the following relationships between the variables:

- If variable C1 is True, then variables A and B have the same value.
- If variable C2 is True, then variables A and D have the same value.
- If variables A and B have the same value, and variables B and D have different values, then variable C1 must be True.
- If variables A and D have the same value, and variables B and D have different values, then variable C2 must be True.
- If variables A, B, and D have the same value, then variables C1 and C2 are undetermined except that C1 = not C2.

The final three relationships constrain the operator selection for the final step in the generated sequence.

Finally, to minimize the number of swaps, we assign a small negative weight to each selection of a no-op operation. To prevent the possibility of invalidating the overall problem logic, the bonus $\beta$ applied to each no-op must satisfy:

$$|\beta|(N - 1) < \textit{smallest logic energy gap}$$

We find it convenient to have the smallest logic-based energy gap be unity, and thus a bonus of $\frac{-1}{N}$ satisfies the requirement.

The number of logical qubits required to define the Hamiltonian grows linearly with the list size when solved using this finite state machine approach – thus scaling much better than the graph search approach which grows factorially. However, the native Hamiltonian contains 3-local terms due to the conditional processing of the selection operation at each stage, necessitating order reduction to obtain QUBOs that can be executed on existing quantum annealing systems.

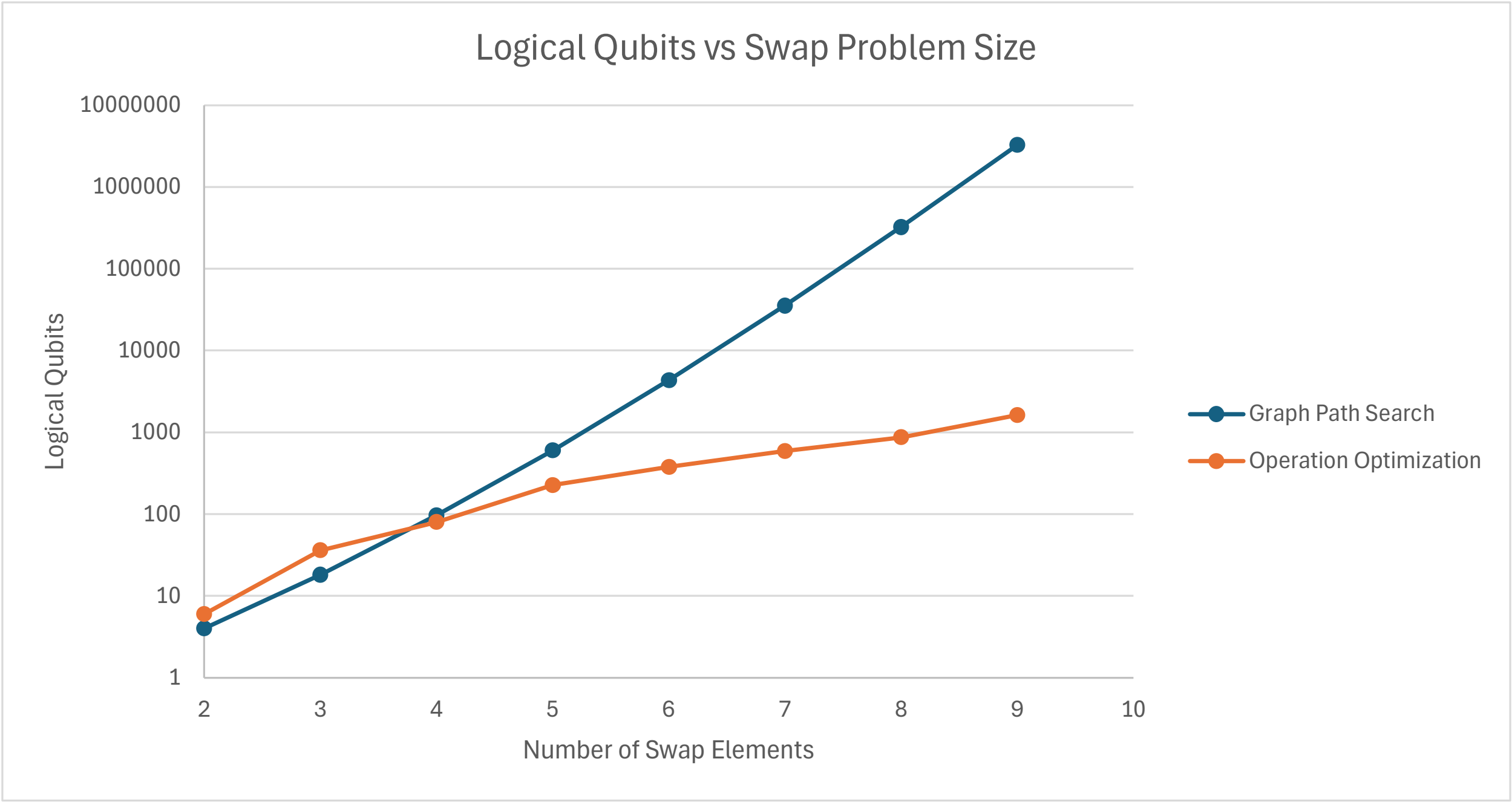

*Figure 3 Comparing the number of logical qubits required to sort an array of numbers via a graph search and optimized sequential operations. Because the number of possible system states (graph nodes) increases factorially with the size of the problem, the graph path search quickly becomes impractical.*

For initial conditions that can be solved in fewer than the maximum number of pairwise swaps (such as initial conditions only 2 swaps from the solution), there will be one or more no-op’s selected. While there is aesthetic satisfaction in having the no-op selections at the end of the sequence, this is not necessary to obtain valid solutions and they are trivially removed for final use. This does mean there are degenerate solutions to the QUBO Hamiltonian corresponding to all permutations of the no-ops within the correct sequence of swaps. The degeneracy can be partially broken in some cases by varying the bonus for no-op’s, with monotonically increasing bonuses for no-op’s at later steps. Doing so increases the required control precision for hardware implementations and decreases the spectral gap between the lowest energy solutions. We considered these more detrimental than the effort required in removing no-op’s from degenerate solutions and so use a constant bonus for no-op’s in this paper.

## Categories of Finite State Machines

Problems that can be modeled using this approach fall into 4 fundamental categories, described by whether there are constraints on the available operations at each step and whether the size of the state machine is constant. The constraints on operation applicability can depend on the state variables, on the step number in the state machine evolution, or other combinations of features. We selected 4 representative problems demonstrating a variety of operation selection constraints, as well fixed-size vs dynamically-size state machines.

| Operations | State size | Example |
| --- | --- | --- |
| Unconstrained operations (all operations valid at all steps) | Fixed size | Solving a Rubik’s cube (3x3x3) in the minimum number of steps. |
| Context-constrained operations | Fixed size | Solving a sliding tile puzzle in the minimum number of steps |
| Pattern-matching operations, which are naturally context-constrained | Variable size | Automated proof generation |
| Variable-input, variable-output context-constrained operations | Variable size | The Minimum Circuit Size Problem (creating a minimal circuit of logic gates to implement a given truth table) |

*Table 1Problem types examined in this paper.*

## III. Solving a 3x3x3 Puzzle Cube

The problem of optimally solving the Rubik’s Cube, i.e. in the fewest number of operations, has been shown to be NP-complete [6], which makes it a natural candidate for exploration via quantum annealing systems. As is conventional in studies of this puzzle, we adopt the standard metric of the number of move counts as the size of the solution. Within this domain, there are two competing conventions for sets of allowed operations: considering only quarter turns (90 degrees, in either clockwise or anticlockwise direction) or those also allowing half turns (180 degrees). For purposes of this paper, the key differences are:

1) In the quarter turn metric, there are 13 operations (including the null operation) to consider, but may require as many as 26 moves to solve a cube [7]

2) In the half turn metric, there are 19 operations (including the null operation) to consider, but requires at most 20 moves to solve any cube. [8]

The differences between the quarter-turn and half-turn metrics do not alter the approach of our solution but do impact the number of logical qubits required to implement the QUBO.

The Rubik’s Cube problem is well-studied and is an intriguing example for the finite state machine optimization approach because the solution space is too large to be explored by graph search approaches. The number of possible initial cube states that can be solved is 43,252,003,274,489,856,000 [9].

Representing the state of the Rubik’s Cube after each operation can be achieved in several ways. Rather than expressing the location and orientation of each sub-cube, we found it more efficient (fewer qubits) to describe the color in each of the 48 moving visible sub-cube faces (the 6 center-face sub-cube faces rotate, but do not move, and therefore need not be modeled). It requires 3 logical qubits to identify which of the 6 face colors are in each of 48 squares, thus requiring 144 logical qubits to represent each state.

**Algorithm 3:** Solving a Rubik’s Cube

**Input:** Initial (scrambled) and Final (solved) states of the cube
**Output:** The ordered sequence of operations, and the state of the cube, at each step

```
for i = 1 to N-1
    select exactly 1 operation for step i
    apply the selected operation to the state at step i-1 to get the state at step i
    if the selected operation was a no-op, apply a bonus to the total energy
end for
```

At any given state of the Rubik’s Cube, all rotation operations are valid for selection. (The no-op is always a valid operation.) To represent the operation selections for the quarter-turn metrics, we require 13 (operations) * 26 (steps) = 338 logical qubits. Combined with (25 internal steps) * (144 qubits per state) = 3600 logical qubits, and the ancillary qubits necessary to express the quarter-turn metrics, the result is $3^{rd}$-order polynomial Hamiltonian with 279,422 terms and 7538 logical qubit variables. Using a greedy algorithm to reduce this to a $2^{nd}$-order QUBO, we find 445,310 terms and 49,010 variables. The dynamic range of the coefficients, including the bonus for no-op’s but excluding any embedding costs, requires 14 bits of control precision.

In contrast, the half-turn metric requires (19 operations * 20 steps) = 380 logical qubits to represent the selection operations and (20 steps * 144 qubits per state) = 2880 qubits, combining with problem logic and ancillary qubits for a PUBO with a total of 310,232 terms and 5,852 logical qubit variables. A greedy order reduction algorithm created a QUBO with 486,488 terms and 49,916 qubit variables. The dynamic range of the coefficients, including the bonus for no-op’s but excluding any embedding costs, requires 14 bits of control precision.

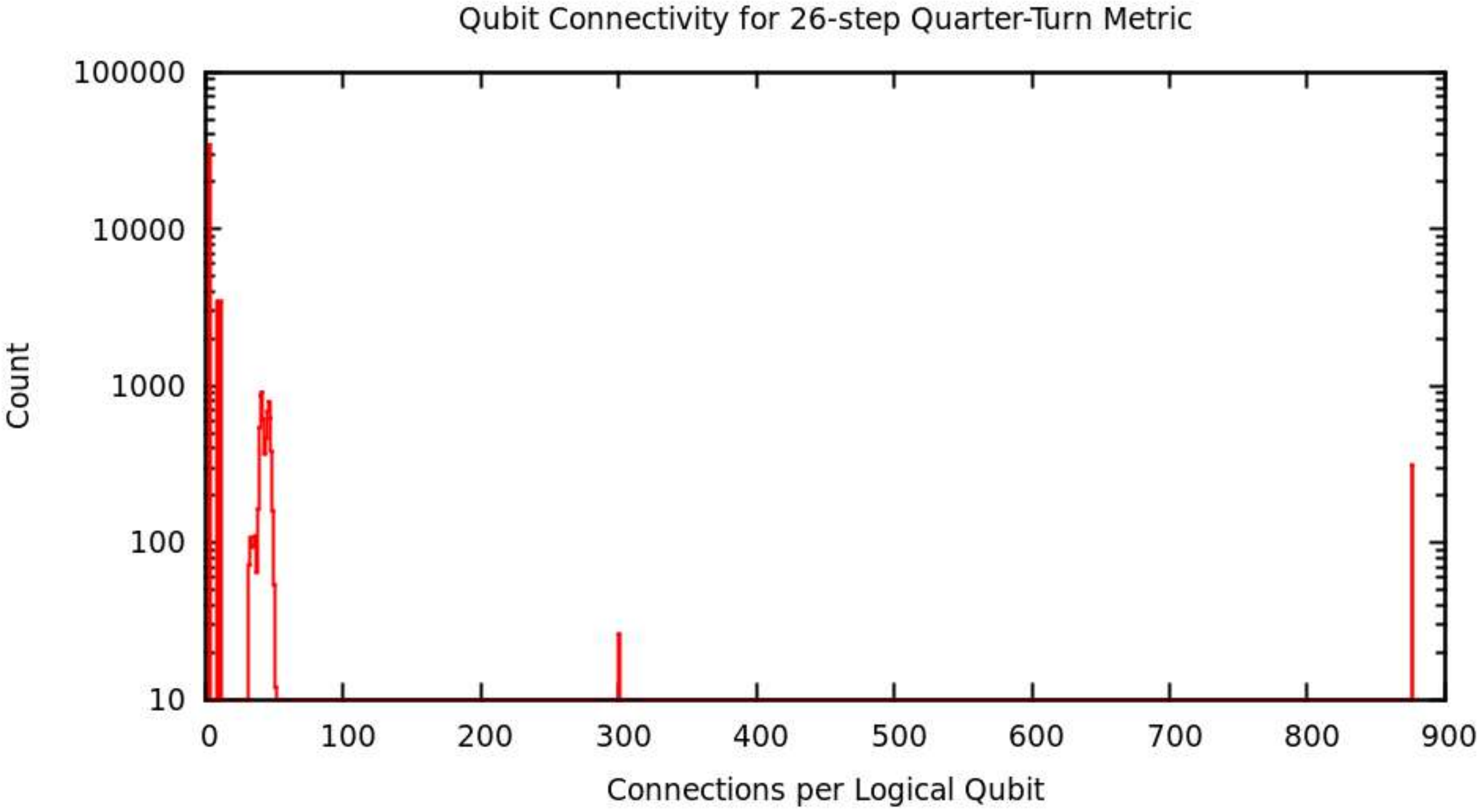

*Figure 4 The connectivity per logical qubit for the QUBO to solve the 26-step Rubik's Cube in the quarter-turn metric. While most qubits have connections to 3 other qubits, there are 312 logical qubits with 876 connections each.*

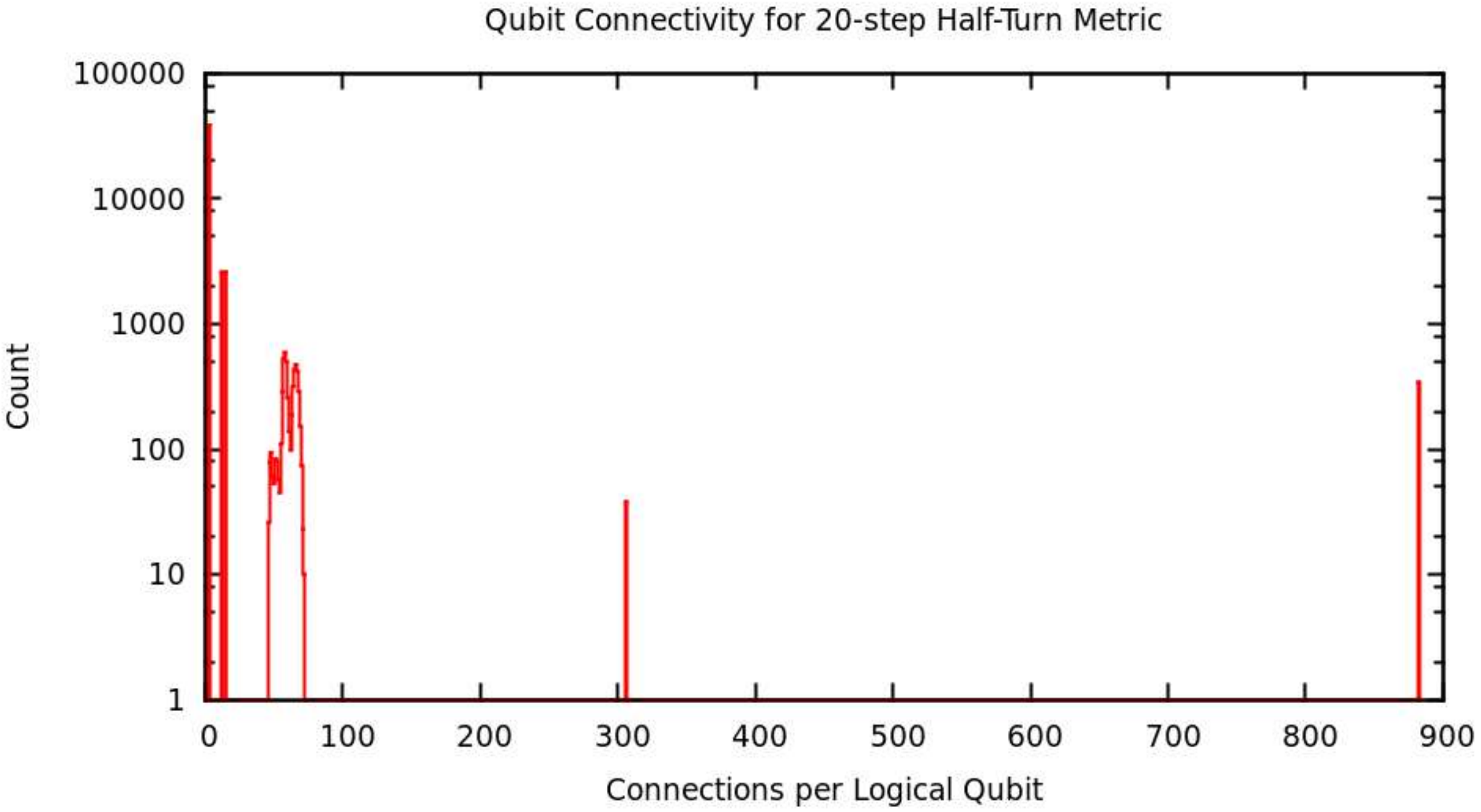

*Figure 5The connectivity per logical qubit for the QUBO to solve the 20-step Rubik's Cube in the quarter-turn metric. There are 342 logical qubits with 882 connections each.*

These QUBOs are too large for hardware and software solvers available at this time, and the high connectivity of the qubit graph will likely prove challenging to embed on near-future physical hardware graphs.

However, validation of the algorithms was possible by solving controlled subsets of the problem space. Starting from a solved cube and performing a known number N of pseudo-randomly chosen rotation operations, we are assured that the resultant mixed cube can be solved in no more than N steps. We created the QUBO for the case of N steps, which was evaluated using software solvers for sufficiently small N.

We used a bespoke software solver that performs a simulated annealing run initialized by an initial steepest descent search, which we found solves problems of this form more efficiently than either steepest descent or simulated annealing alone. Our version also retains all degenerate solutions found within the defined search time, which is useful for examining results (see Figure 6).

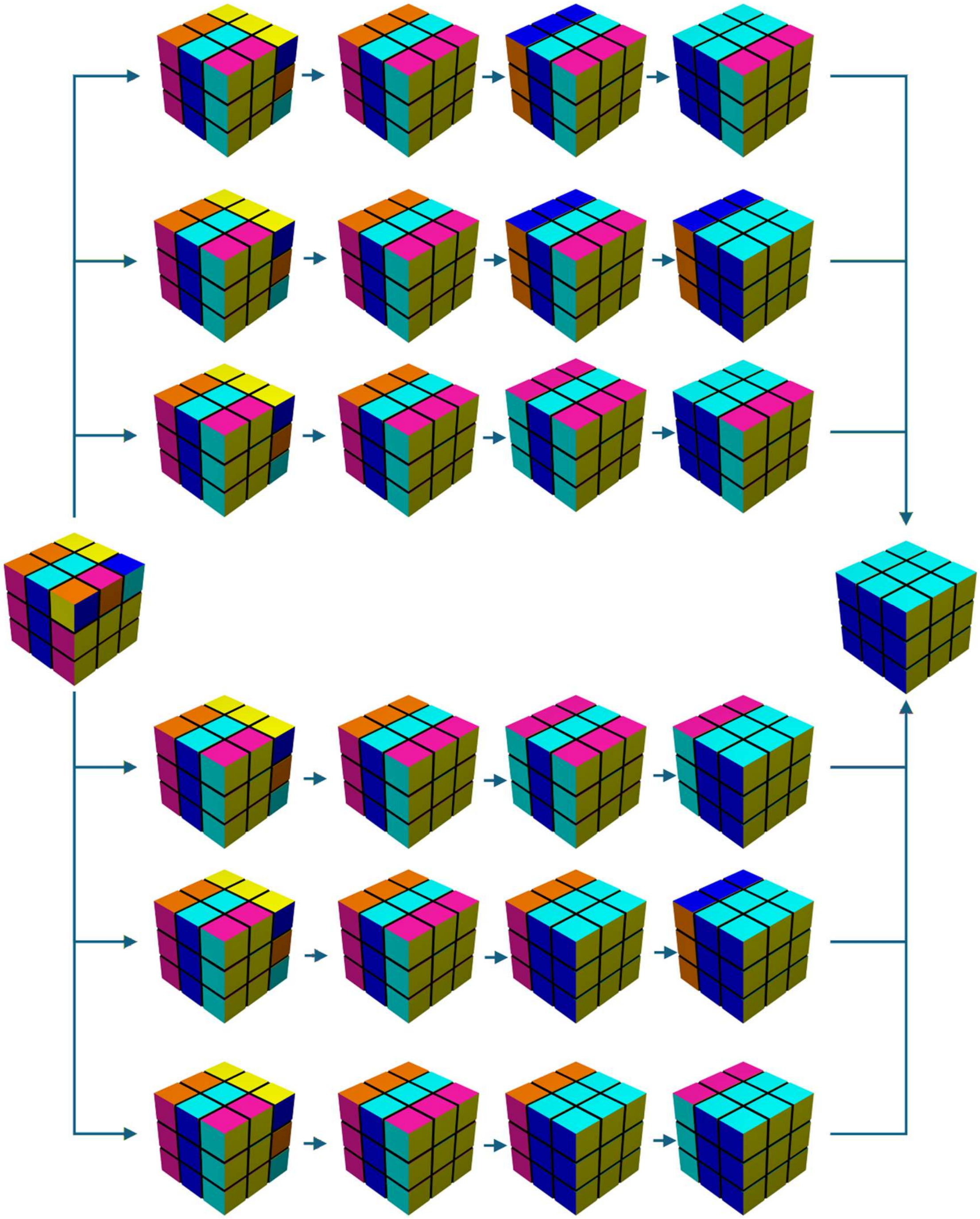

*Figure 6 Solving a Rubik's cube initialized 5 moves from solved. The QUBO produced a 6-way degenerate set of solutions, all of which were found by the software solver.*

Validation of the optimization was observed in cases where the solution had fewer non-null rotations than were used in generating the initial state of the cube.

The length of the optimal solution, known as “God’s Number” for the cube state, is trivially obtained by subtracting the number of no-op rotations from the total solution length.

## IV. State-dependent Operation Constraints: The Sliding Tile Puzzle

In contrast with the Rubik’s Cube, where all rotation operations are valid at each system state, the Sliding Tile Puzzle has operations whose validity is dependent on the state of the system. Tiles can only be moved into an empty adjacent space. Further, depending on the location of the empty space in the puzzle, the number of tiles that can be moved varies from 2 (the empty space is in a corner) to 4 (the empty space is in the middle). This complicates the selection of the operation to apply at each state and requires a modification of the algorithm.

We consider the 3x3 sliding tile puzzle and consider only the 1-tile-movement metric for this paper. There is an alternate metric in which certain empty space locations permit moving 2 colinear tiles as one operation. We do not consider that case here.

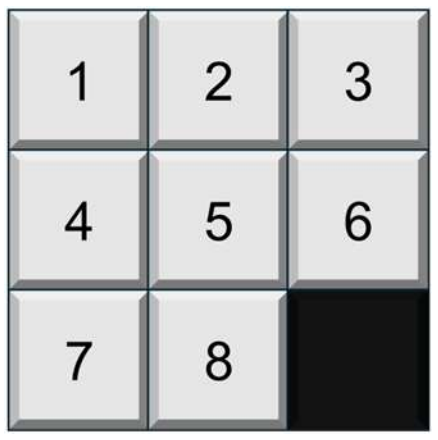

*Figure 7 The 3x3 sliding tile puzzle, in the solved state.*

The graph of possible states which can be solved is easily obtained by recursive state generation using the available operations. There are ½ 9! = 181,440 such states, which form the vertices of the problem graph with 181,439 edges and a maximum graph distance of 31 from the solved state. Therefore, solving the arbitrary 3x3 puzzle requires at most 31 one-tile moves. (see Figure 8)

We describe the state of the system as a list of 9 positions, each of which can be a number from 0 (empty) to 8. Thus, we require 4 qubits to represent the state of each position, and a total of 36 qubits to represent the state of the puzzle at any given step.

Operations in the one-tile-move metric are equivalent to pairwise swaps between adjacent puzzle locations, which are valid in the case that one of the pair is empty. Additionally, we add a no-op operation as a possible choice, to allow optimization of the solution to the minimum number of non-trivial operations. Thus, a total of 12 possible pairwise swaps + 1 no-op = 13 operations available for consideration at each step, although at most 5 operations will be valid at any one time. The no-op is always valid.

**Algorithm 4:** Solving a Sliding Tile Puzzle

**Input:** Initial (scrambled) and Final (solved) states of the puzzle
**Output:** The ordered sequence of operations, and the state of the puzzle, at each step

```
for step i = 1 to N-1
    for each non-null operation swapping positions j, k
        swap_j_k is valid flag = (position j is empty at step i-1) OR (position k is empty at step i-1)
    end for
    select exactly 1 valid operation for step i
    apply the selected operation to the state at step i-1 to get the state at step i
    if the selected operation was a no-op, apply a bonus to the total energy
end for
```

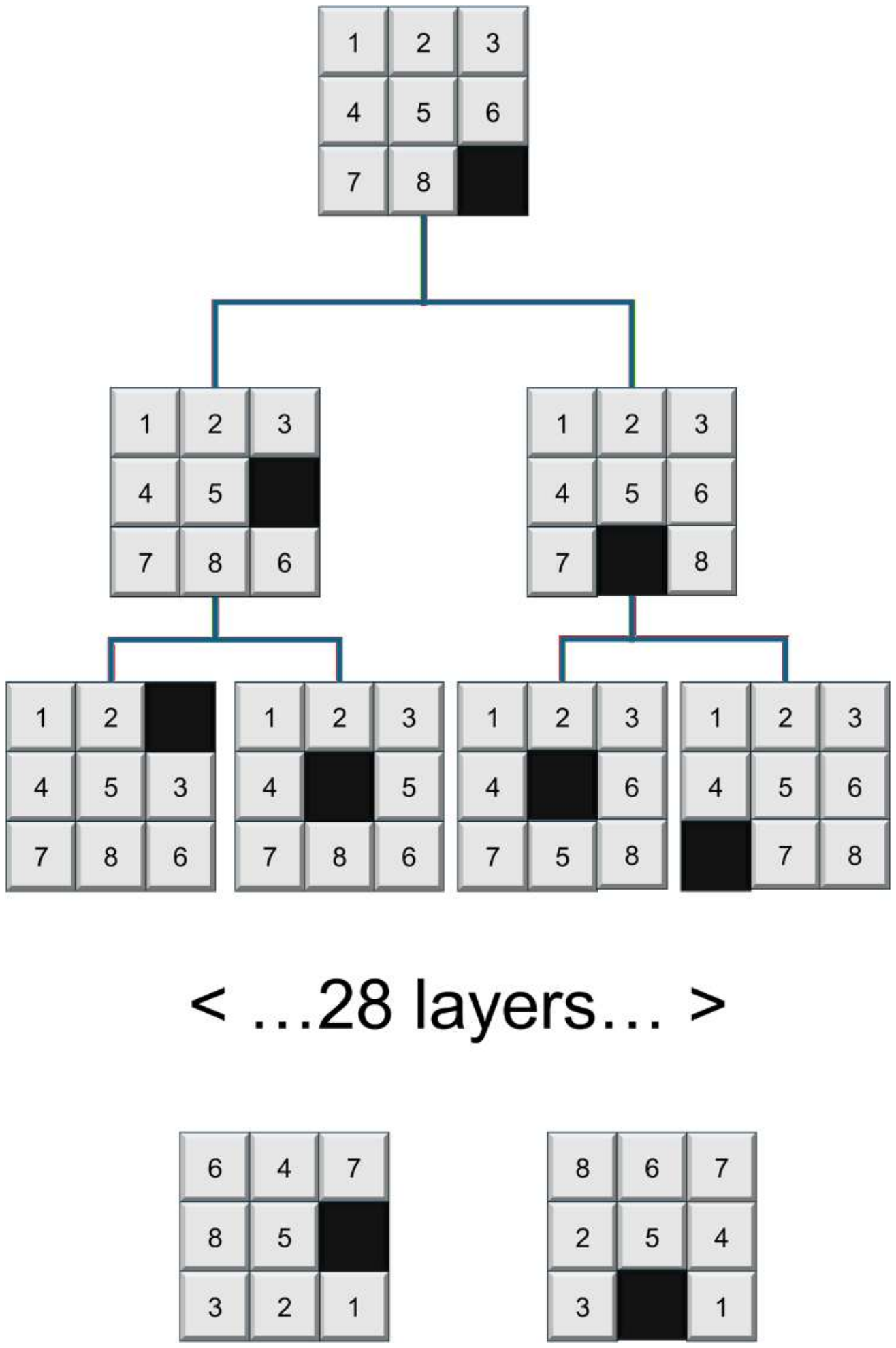

*Figure 8 A graph of the possible states of the 3x3 sliding puzzle that connect to the solved state. There are 2 puzzle states that are 31 operations from the solved state, shown at the bottom of the graphic.*

Forming the full solution for a maximum of 31 steps results in a $3^{rd}$-order polynomial Hamiltonian with 54,471 terms of 3990 logical qubits. After the application of a greedy order-reduction algorithm, the result is a QUBO of 69,255 terms of 7686 logical qubits. Having far fewer operations and a smaller state representation than the Rubik’s cube, the 3x3 sliding tile puzzle has a QUBO with lower qubit connectivity, as seen in Figure 9. The dynamic range of qubit coefficients (before any embedding costs) requires 10 bits of control precision.

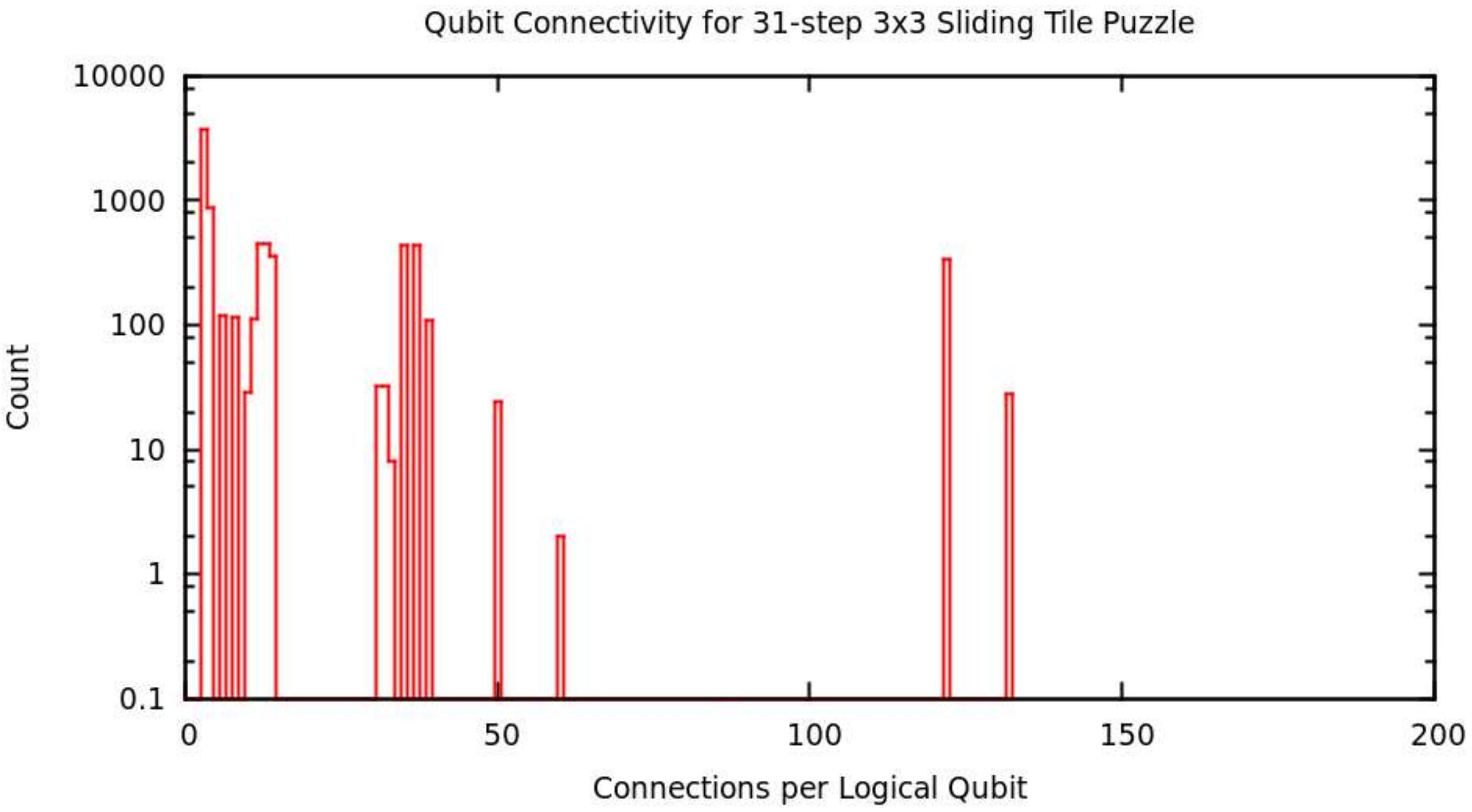

*Figure 9 Number of connections per qubit for the 3x3 sliding tile puzzle. There are 28 logical qubits with a maximum 132 inter-qubit connections.*

As with the Rubik’s Cube problem, the full sliding tile puzzle QUBO is too large for current hardware or software solvers, however smaller variants can be created by forming initial states a known maximum difference from the solved state and the QUBO evaluated with a software solver. An example of a 5-step solution can be seen in Figure 10.

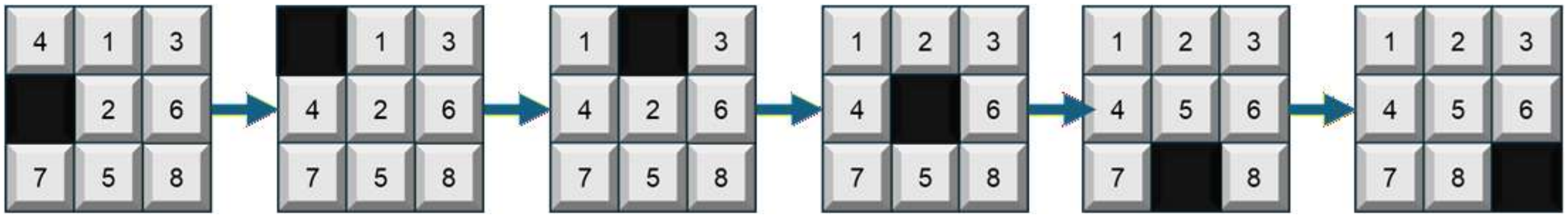

*Figure 10 A solution of a 5-step-from-solved initial state for the sliding tile puzzle, from a 986-qubit QUBO solved via software.*

To evaluate the ability to optimize (find the shortest solution), we ran a 5-step problem with an initial condition known to be 3 steps from the solution. The software solver found 3 solutions of the expected 10 degenerate cases of 3 non-trivial steps and 2 no-ops (see Figure 11). These solutions were correct, but this run did not find all ground states of the Hamiltonian – a known limitation of annealing approaches [10].

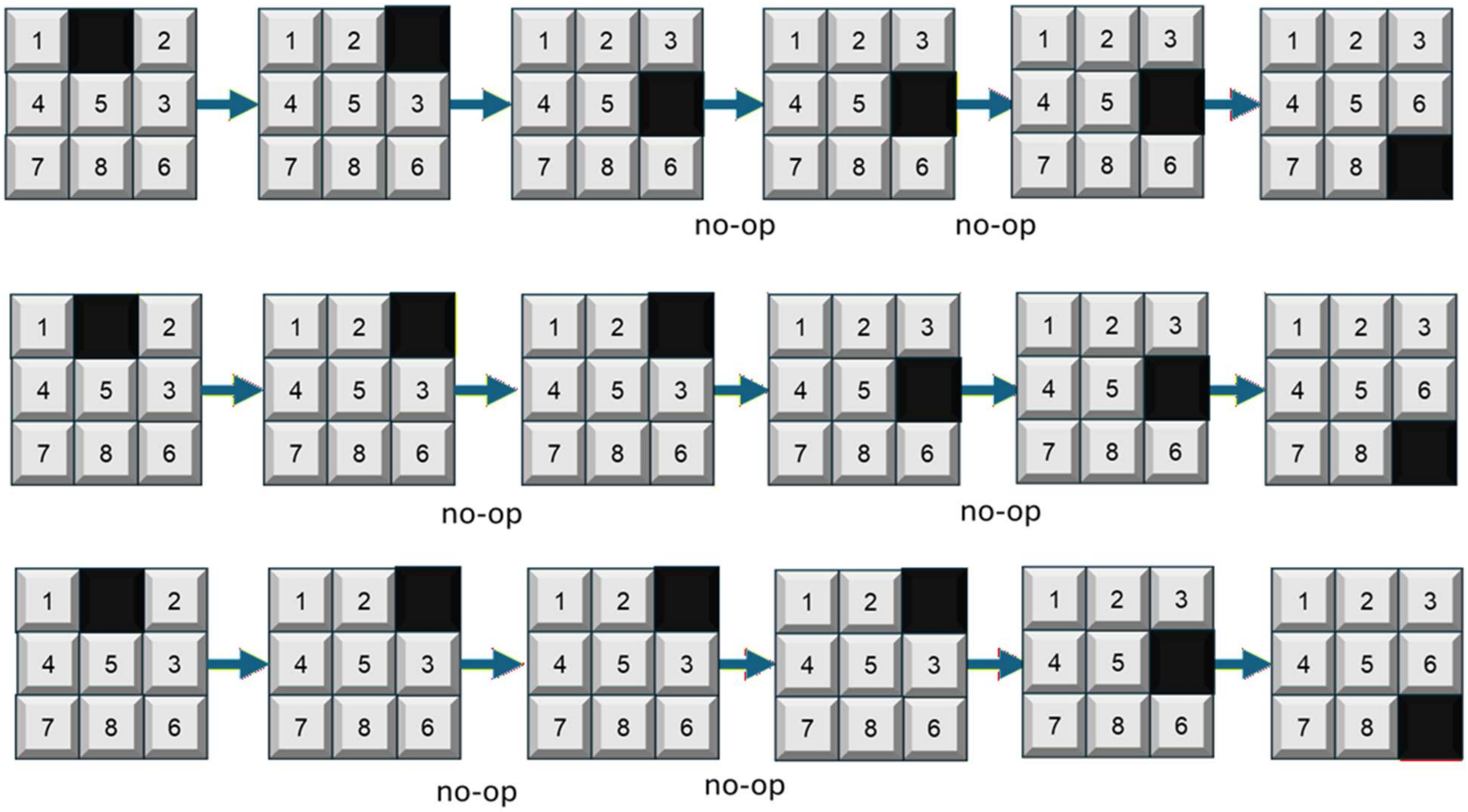

*Figure 11 Three (of computed 10) degenerate solutions found via our QUBO software solver in 1 hour for a 5-generation-deep FSM with an initial condition 3 steps from the solution. In all cases, the same 3 non-trivial operations are intermixed with 2 no-ops.*

## V. Pattern-based Lexical Replacement: Automated Proof Generation

We consider problems where the size of the finite state machine is variable, such as lexical pattern-matching and replacement. One simple example of this, inspired by Wolfram’s cellular automata-based proof generation [11], represents logic proofs from axioms defined as lexical replacement. In this approach, the sequential application of axioms to an initial true state results in a series of true statements (in that axiomatic math). We replicate that approach using QUBO-generated finite state machine sequences in which we specify the axioms (operations), initial state, and final state (theorem to be proven).

Depending on the pattern replacement of the axioms, the number of symbols in the proof can vary from step to step. Unlike the dynamic memory allocation systems available in classical software development, quantum annealing algorithms cannot reuse qubits during a given run and so more closely resemble development techniques for embedded systems. Accordingly, we approximate this capability by defining a maximum size for the FSM state at compile time and flagging unused variables in the state as empty.

The pattern-matching portion of the algorithm necessitates a logical AND of the checks for each position in the pattern, which nominally creates an $N+2$ local Hamiltonian term for $N$-length patterns. We addressed this by automated pairwise reduction of the term, at the nominal expense of additional ancillary qubits.

**Algorithm 5:** Proof generation

**Input:** Initial state, final proof state
**Output:** The ordered sequence of axiom application and lexical replacement

```
for step i = 1 to N-1
    for each replacement rule
        for each possible starting position j
            rule at this position is valid = (⋀_k(pattern[k] == state[j + k] at step i − 1) AND
                        (result does not run off the end of the state)
        end for loop over possible starting position
    end for loop over each replacement rule
    select exactly 1 valid operation for step i
    apply the selected operation to the state at step i-1 to get the state at step i
    if the selected operation was a no-op, apply a bonus to the total energy
end for over internal steps
```

We consider the following example, given by [11] on page 776 as a usage of cellular automata for lexical replacement and proof generation. A full proof generating system requires a larger set of tokens, and possibly a large set of rules representing the axioms of the system. However, a small example suffices as the proof-of-concept. We consider a system whose non-empty cells have two possible states, 0 and 1, subject to the following replacement rules:

| Rule | Input Pattern | Output Pattern |
| --- | --- | --- |
| 0 | 0 | 00 |
| 1 | 0 | 11 |
| 2 | 1100 | 01 |

*Table 2 Cell pattern replacement rules.*

We construct a QUBO to find the optimal (fewest) set of pattern replacements to transform the state 010 to the state 101.

The initial and final states are of length 3; we allocate states with a length of 5 to allow intermediate states to have working room. Allowing three intermediate steps between the initial and final states for replacements, we have an initial system history shown in Figure 12.

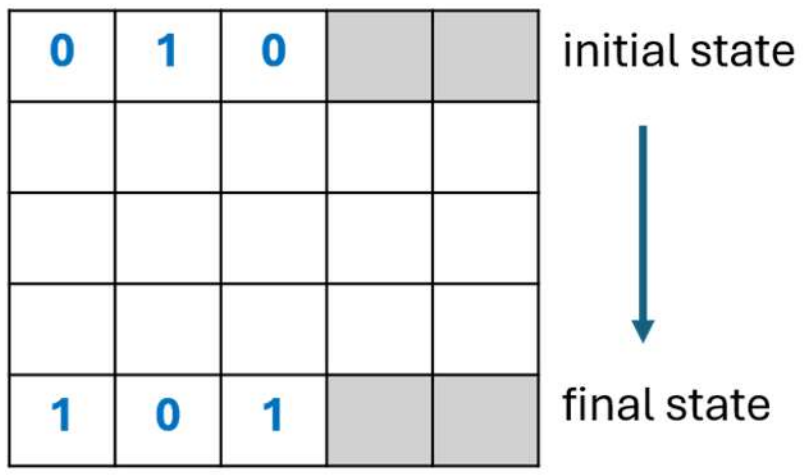

*Figure 12 A representation of the lexical replacement problem. The first row indicates the initial state, with 3 populated and 2 empty cells. Each subsequent row reflects the state after one operation. The final state is defined in the last row. Cells shown in gray are empty, spaces shown as blank white are unknown in this initial condition.*

We require 2 logical qubits to represent the state of each cell at each generation of the finite state machine, including the indication of an empty cell. Lexical replacement systems with more tokens would require more logical qubits for each cell, but the overall algorithm is unchanged.

The initial compilation of this example results in a fifth-order polynomial Hamiltonian with 384 logical qubit variables and 1983 terms. After order reduction, a QUBO of 526 logical qubit variables over 2490 terms was generated. This QUBO requires 10 bits of control precision (as determined from the dynamic range of the coefficients), before consideration of embedding onto a hardware qubit graph.

We used a software solver for the QUBO, which identified the 8 degenerate solutions in approximately 45 minutes of run-time. There are 2 non-trivial sequences of operations that minimally solve this problem, and our choice of 3 intermediate states creates permutations of these two sequences with various placement of no-ops.

| | | | | |
|---|---|---|---|---|
| 0 | 1 | 0 | | |
| 0 | 1 | 0 | 0 | |
| 0 | 1 | 0 | 0 | |
| 1 | 1 | 1 | 0 | 0 |
| 1 | 0 | 1 | | |
| 0 | 1 | 0 | | |
| 1 | 1 | 1 | 0 | |
| 1 | 1 | 1 | 0 | 0 |
| 1 | 0 | 1 | | |
| 1 | 0 | 1 | | |
| 0 | 1 | 0 | | |
| 0 | 1 | 0 | 0 | |
| 1 | 1 | 1 | 0 | 0 |
| 1 | 1 | 1 | 0 | 0 |
| 1 | 0 | 1 | | |
| 0 | 1 | 0 | | |
| 1 | 1 | 1 | 0 | |
| 1 | 1 | 1 | 0 | |
| 1 | 1 | 1 | 0 | 0 |
| 1 | 0 | 1 | | |
| 0 | 1 | 0 | | |
| 1 | 1 | 1 | 0 | |
| 1 | 1 | 1 | 0 | 0 |
| 1 | 1 | 1 | 0 | 0 |
| 1 | 0 | 1 | | |
| 0 | 1 | 0 | | |
| 0 | 1 | 0 | | |
| 1 | 1 | 1 | 0 | |
| 1 | 1 | 1 | 0 | 0 |
| 1 | 0 | 1 | | |
| 0 | 1 | 0 | | |
| 0 | 1 | 0 | 0 | |
| 1 | 1 | 1 | 0 | 0 |
| 1 | 1 | 1 | 0 | 0 |
| 1 | 0 | 1 | | |
| 0 | 1 | 0 | | |
| 0 | 1 | 0 | | |
| 0 | 1 | 0 | 0 | |
| 1 | 1 | 1 | 0 | 0 |
| 1 | 0 | 1 | | |

*Figure 13 The eight solutions of the lexical replacement example, presented in the order found by the software solver.*

The trivial removal of the no-op’s shows the two shortest sequences:

| | | | | |
|---|---|---|---|---|
| 0 | 1 | 0 | | |
| 0 | 1 | 0 | 0 | |
| 1 | 1 | 1 | 0 | 0 |
| 1 | 0 | 1 | | |

apply rule 0 at position 3
apply rule 1 at position 1
apply rule 2 at position 2

| | | | | |
|---|---|---|---|---|
| 0 | 1 | 0 | | |
| 1 | 1 | 1 | 0 | |
| 1 | 1 | 1 | 0 | 0 |
| 1 | 0 | 1 | | |

apply rule 1 at position 1
apply rule 0 at position 4
apply rule 2 at position 2

*Figure 14 The two shortest replacement sequences to change the first row to the last row.*

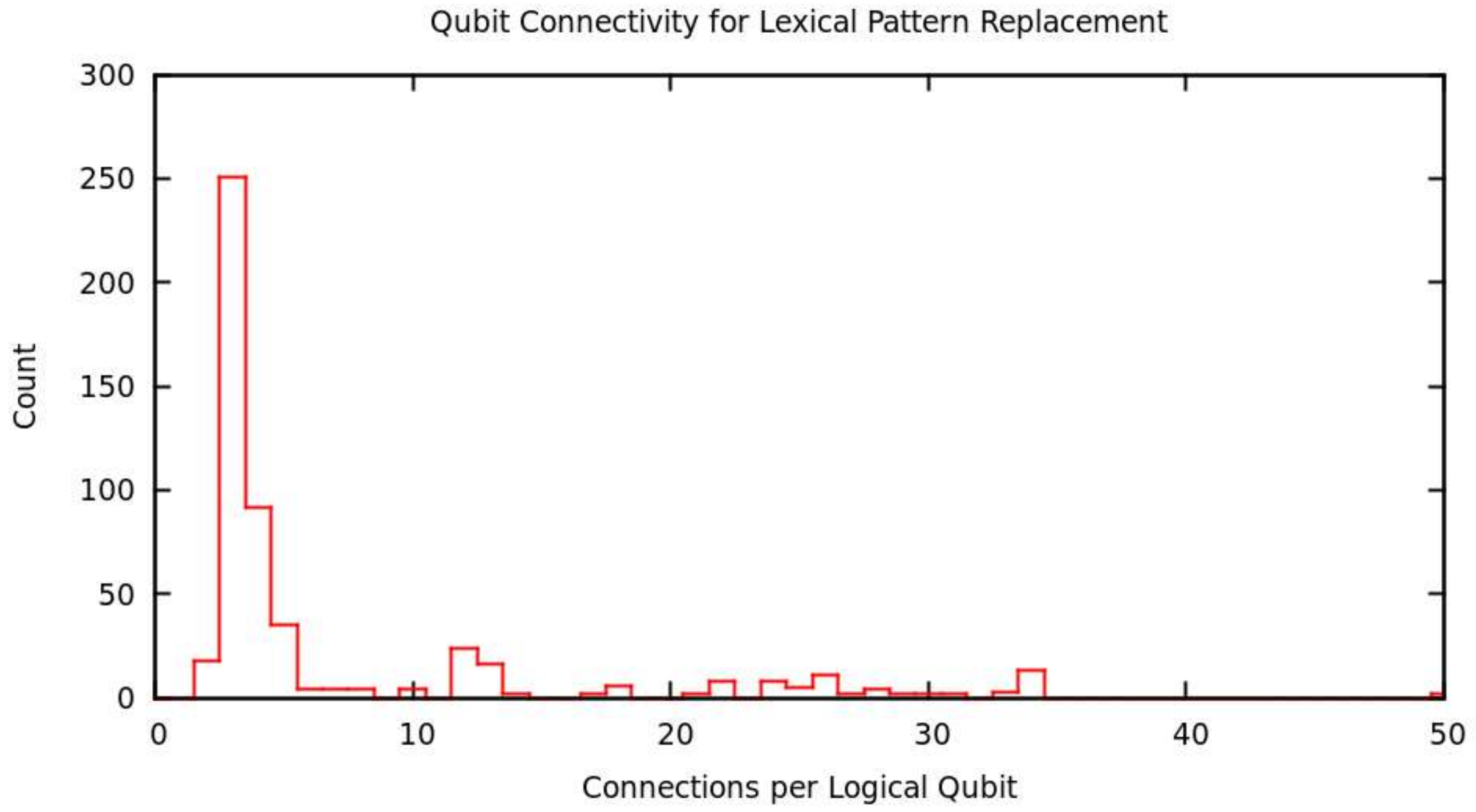

*Figure 15 The logical qubit connectivity distribution for the simple proof example QUBO. The distribution peaks at 3 connections per qubit, the mean is 7 connections per qubit, and the tail extends to 50 connections.*

While the software solution of the resultant QUBO verified the algorithm performed as expected, it is not clear that this approach is either practical or advantageous in the era of numerous classical automated proof and proof-assistance software.

There are other algorithmically-related problems for which this approach might prove valuable – in which partial state replacement via patterns, for which each intermediate state in the sequence is valid (according to some constraints), and additional constraints are applied. Chemical compound production via consecutive reactions, as well as genetic manipulation via CRISPR and related approaches, could be amenable to such optimization. Further consideration is warranted, but we do not address such in this paper.

## VI. Computational Rules: The Minimum Circuit Size Problem

The Rubik’s Cube and Sliding Tile Puzzle problems involved variable copy operations, and the pattern-matching of the Automated Proof Generation had replacement operations involving the copying of values from the chosen axiom operation. We proceed now to operations on the state that are computational in nature, where the new state variable is determined by a (possibly complicated) algorithm.

A convenient example of this approach is the application of logic gates as the operations, and the cell states correspond to the Boolean values of data on circuit lines between the gates. This problem has multiple input/output data sets, specifically the Truth Table of the circuit to be implemented.

In the formal definition of the Minimum Circuit Size Problem (MCSP) [12], the question is asked whether there is a circuit of size $\leq s$ that implements a given Truth Table. We consider here a stronger form of the question and construct a Hamiltonian whose global minimum energy is obtained for the smallest circuit size for the given Truth Table, using only those gates defined as being available for the problem.

As an example for the MCSP, we consider the Truth Table for a half-adder.

| Input A | Input B | Output High | Output Low |
| --- | --- | --- | --- |
| 0 | 0 | 0 | 0 |
| 0 | 1 | 0 | 1 |
| 1 | 0 | 0 | 1 |
| 1 | 1 | 1 | 0 |

*Table 3 The Truth Table for a half-adder circuit.*

We allow the following operations, providing both the standard logical gates as well as operations necessary for circuit construction (copy) and optimization (no-op):

```
NOT  AND  OR   XOR  COPY NOOP
```

The COPY operator represents a branched line, in which a single input line is fed into two output lines.

The cell value at each generation of the finite state machine represents the computed state after a single gate operates on the prior generation. To implement the full Truth Table, we create a subgraph for each line of the Truth Table with each subgraph having the same ordering of operations but different input and outputs. This construct simultaneously constrains the circuit over each line in the Truth Table, such that the Hamiltonian’s global minimum is reached only when every line in the Truth Table is satisfied. By applying a penalty for each logic gate used, we can minimize the circuit size – thus solving the problem.

While the formal version of the MCSP minimizes the number of logic gates, our formulation provides additional optimization opportunities. The penalty terms could vary by gate type to minimize the total area on an integrated circuit. It is also a matter of choice as to whether the COPY operator should be given a penalty – it is not a logic gate but would consume space on an integrated circuit, which may be a consideration.

The construction of the algorithm to create the QUBO differs from the lexical replacement in these key respects:

1. In lexical replacement, the input patterns are assumed to be sequential cells. Logic gates may be connected to any of the ‘lines’ in the previous generation for their input.
2. The output must be computed, rather than copying from a pre-defined pattern.

**Algorithm 6:** The Minimum Circuit Size Problem

**Input:** Initial state, final state for each line of the Truth Table
**Output:** The ordered sequence of gates

```
for each internal generation step i
    for each possible gate operation
        for each possible set of inputs j
            the gate for this set of inputs is valid if (the input cells are not empty) AND
                        (result does not run off the end of the state)
        end for loop over possible gate inputs
    end for loop over each gate operation
    select exactly 1 valid operation for step i
    for each line in the truth table
        apply the selected operation to the subgraph state at step i-1 to get the state at step i
    end for loop over lines in truth table
  if the selected operation wasn’t a no-op, apply a penalty to the total energy
  end for over internal steps
end for loop over all lines in the truth table
```

We define a finite state machine with 5 generations to solve the problem, and a maximum state width of 5 cells (corresponding to a maximum of 5 circuit lines). Compilation of the algorithm for the half-adder Truth Table produces a $4^{th}$-order Hamiltonian polynomial with 749 logical qubit variables in 9241 terms. After order reduction, a QUBO was produced with 1093 logical qubit variables and requiring 11 bits of control precision for the coefficients.

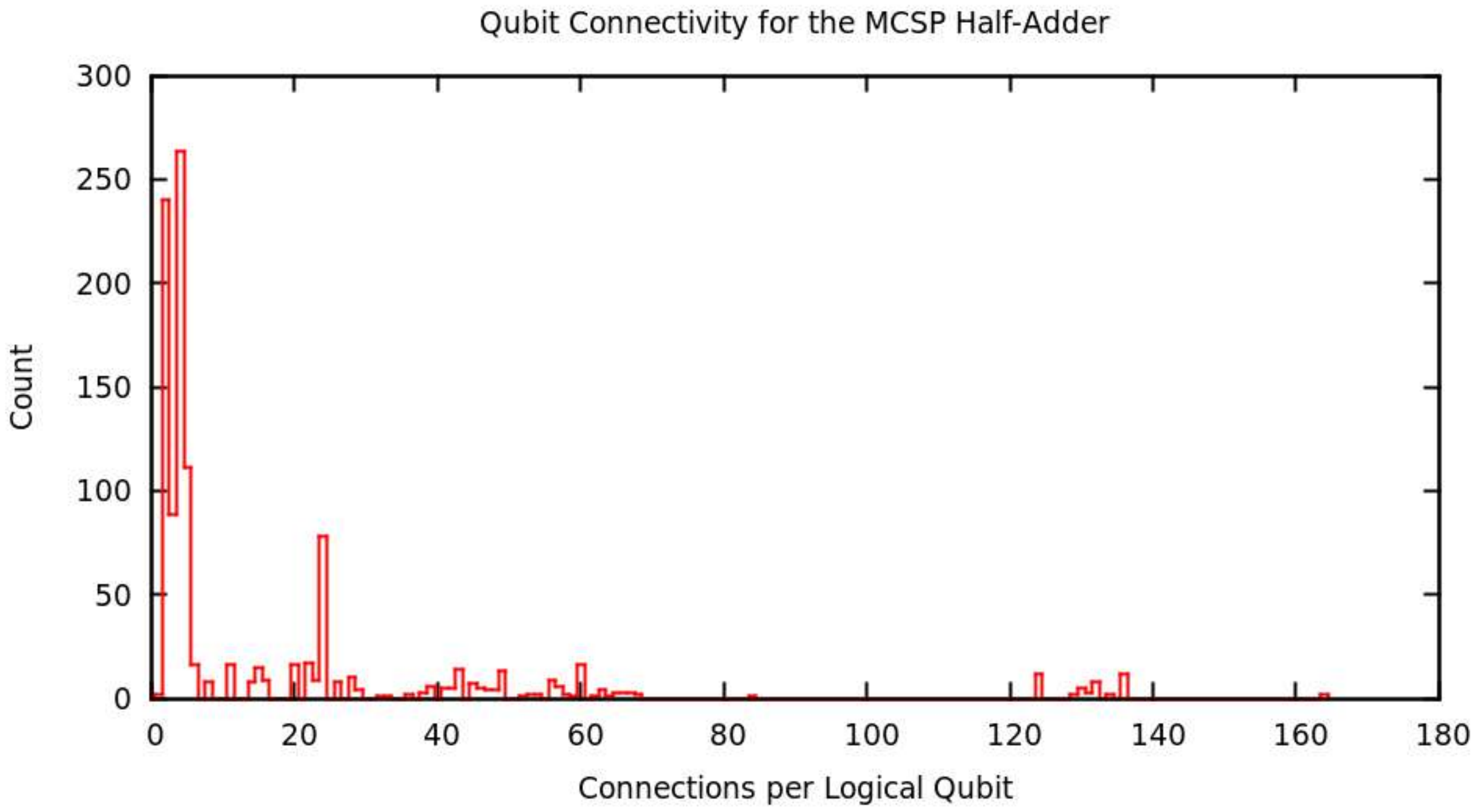

*Figure 16 Qubit connectivity for the half-adder Minimum Circuit Size Problem Hamiltonian QUBO. The mean number of connections per logical qubit is 17, and the maximally-connected qubit had 164 connections.*

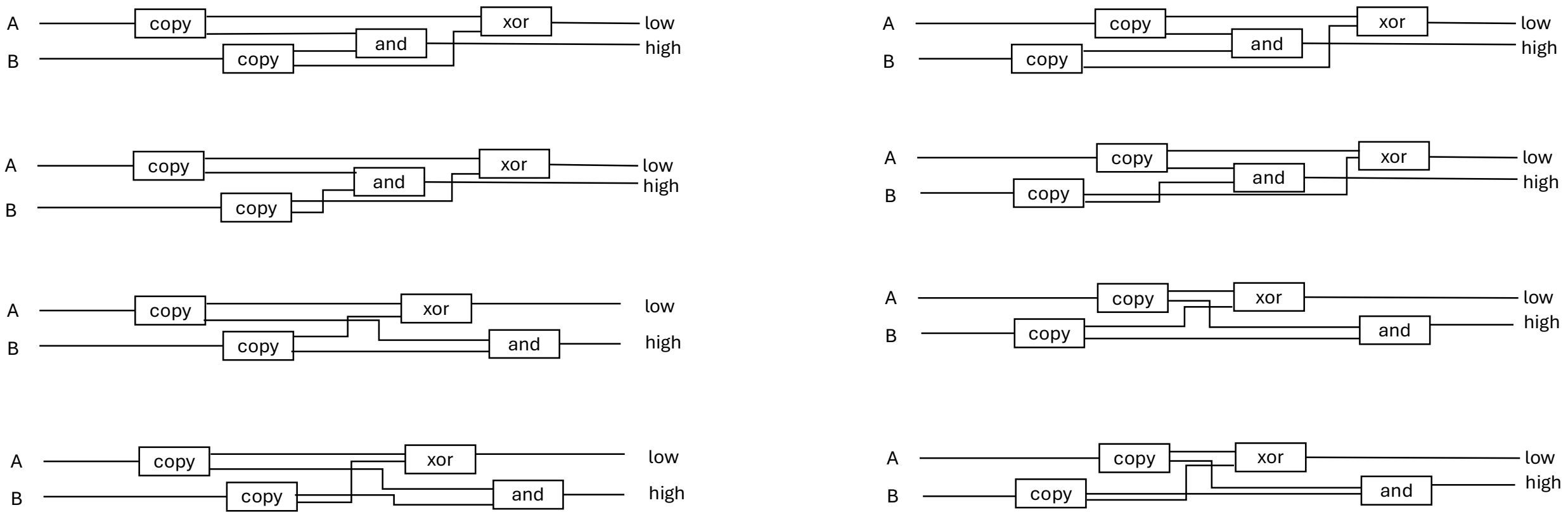

*Figure 17 The 8 degenerate solutions to the half-adder problem, as solutions of the MCSP Hamiltonian. The QUBO was solved via software.*

Figure 17 shows the solutions to the QUBO, translated into the more familiar circuit diagram format.

Historically, the Minimum Circuit Size Problem asks whether a given Truth Table can be implemented using no more than a given number of gates. The QUBO formulation of the problem implicitly answers that question by providing, when successfully run to determine its lowest energy state, the smallest number of gates to implement the Truth Table.

The Minimum Circuit Size Problem, of the four examples shown in this paper, has perhaps the best argument for further development. The problem space for N operators and M steps scales exponentially, $O(N^M)$, while the number of qubits required to represent the problem scales as $O(NM)$ before order-reduction. This could provide a meaningful advantage over classical approaches. If quantum annealing systems supporting 3-local terms in the Hamiltonian can be constructed, then this category of problems could benefit considerably by removing the need for order-reduction ancillary qubits.

# VII. Future Work

## Compiler optimization

Our approach to the Minimum Circuit Size Problem may be applicable to traditional software compilers. The ability to minimize either the number of computational steps for a given truth table or minimize the total run time for operations that do not execute in the same run-time, is essential for the optimization of executable binary code during the software compilation process. The structural similarity between finite state machine execution and functional programming suggests there may be advantages in merging those techniques.

## Component selection in system design

In the effort to reduce costs for new systems by using off-the-shelf components, there are often complex optimization and satisfiability criteria to meet: size, weight, and power (SWaP) constraints, component interface compatibility, etc. The selection of components from a catalog of available parts becomes the operations in an FSM model, and any compatibility interface limitations can be expressed as validity checks on the available operations. Optimization can then be applied to both ensure all criteria (such as total power consumption, total weight, etc.)

can be enforced, as well as possibly optimizing for total system cost as the sum of costs of the components.

### Quantum Gate Array Algorithms

The similarity of the circuit designs in Section VI with the diagrams defining quantum gate array algorithms suggests the possibility of using this QUBO-based FSM approach to design and optimize quantum gate array algorithms. This would require:

1) Expressing quantum gate operations in this construct
2) Expressing qubit states

We anticipate the second item to be the more difficult of the two requirements.

### Parallel Optimization

In this paper, we explicitly considered strictly sequential state operations and did not address parallel execution. Additional operator selection constraints would be required to ensure self-consistency during parallel operator execution but given the difficulty of crafting optimal and thread-safe algorithms in classical software development, it may prove useful to explore the optimization of such algorithms using an enhanced version of the techniques we presented herein.

## VIII. Conclusions

As with Cellular Automata, the generations of Finite State Machines can be expressed as a single Hamiltonian. We have shown that optimizations of FSM sequences can be represented as QUBOs, and these can be used to solve a variety of classical computer science problems. We have provided algorithms to determine the “God’s Number” of a Rubik’s Cube and determine the Minimum Circuit Size of an arbitrary truth table – both of which are without efficient classical algorithms.

The practicality of these algorithms in the near term is an open question. We evaluated the correctness of the algorithm using a software solver, and while we noted the size of the QUBO (in terms of logical qubits), the connectedness of the logical qubit graph, and the required control precision (as bit resolution for the QUBO coefficients), the ability to embed the QUBOs on any given hardware system and successfully converge to a ground state of the Hamiltonian was not tested. We note that the advent of quantum annealing hardware supporting 3-local terms in the Hamiltonian would be a considerable help to the algorithms presented here.